\pdfoutput=1
\documentclass[journal]{IEEEtran}

\usepackage{amsmath,amssymb}
\usepackage{booktabs}
\usepackage{graphicx}
\usepackage{array}
\usepackage{tabularx}
\usepackage{cite}
\usepackage[hidelinks]{hyperref}
\graphicspath{{figures/}}

\begin{document}

\title{LegitOnEdge: A Reliability Benchmark\\ for Agentic LLMs on Edge Devices}

\author{Jiajun~Wu,~\IEEEmembership{Student~Member,~IEEE,}
        Yuanzhuo~Xu,
        Jiayu~Zhou,~\IEEEmembership{Member,~IEEE,}
        Xiaoguang~Niu,~\IEEEmembership{Member,~IEEE,}
        Henry~Leung,~\IEEEmembership{Fellow,~IEEE,}
        and~Steve~Drew,~\IEEEmembership{Member,~IEEE}%
  \thanks{Jiajun Wu, Henry Leung, and Steve Drew are with the Department of Electrical and Software Engineering, University of Calgary, Calgary, AB T2N 1N4, Canada (e-mail: jiajun.wu1@ucalgary.ca; leungh@ucalgary.ca; steve.drew@ucalgary.ca).}%
  \thanks{Yuanzhuo Xu and Xiaoguang Niu are with the School of Computer Science, Wuhan University, Wuhan 430079, Hubei, China (e-mail: xyzxyz@whu.edu.cn; xgniu@whu.edu.cn).}%
  \thanks{Jiayu Zhou is with the School of Information, University of Michigan, Ann Arbor, MI 48109 USA (e-mail: jiayuz@umich.edu).}}

\markboth{IEEE Transactions on Reliability}%
  {Wu \MakeLowercase{\textit{et al.}}: LegitOnEdge: A Reliability Benchmark for Agentic LLMs on Edge Devices}

\maketitle

\begin{abstract}
Large language model (LLM) agents are moving out of the data center and onto edge hardware, where they reason and act on the device itself, next to the data. The model to deploy is usually chosen from traditional benchmarks that rank candidates by capability, their accuracy on reasoning, mathematics, and tool use. Capability, however, is necessary but not sufficient for dependable operation. After deployment, reliability behavior such as the latency tail, output stability, and calibration depends as much on the hardware and software substrate as on the model, and no traditional benchmark reports it. We present LegitOnEdge, a benchmark that measures the reliability of an agentic LLM on the edge device where it will run. We evaluate five instruction-tuned models on two real edge devices, an NVIDIA Jetson Orin Nano and a DGX Spark, across four workloads. The benchmark makes three contributions. First, it scores the model and the device as one unit rather than the model alone, because that pairing decides how an agent behaves once deployed. Second, it offers two test modes, a thorough standard run and a five-minute mega-quick screen for a fast first read of a model-and-device combination. Third, it shows the pairing is decisive, since the same model with identical weights completes about half of a small multi-step agentic task suite on one device but almost none on another at matched capability. LegitOnEdge lets a practitioner rank candidate configurations by measured reliability under the deployment's own priorities, which a traditional benchmark alone cannot provide.

\end{abstract}


\section{Introduction}
\label{sec:intro}

Advances in edge hardware and inference software now let capable large language model (LLM) agents run outside the data center, on the edge device itself. Quantized models with a few billion parameters now run on-device on embedded GPUs such as the NVIDIA Jetson Orin Nano, where they drive autonomous agents for robotics~\cite{atlasv2_2025}, industrial monitoring, and field-deployed and clinical assistants~\cite{medaide2024}. Edge execution is attractive because it removes the network round trip, keeps sensitive data on the device, and lets an agent continue to act when connectivity is intermittent~\cite{shi2016edge}. In current practice, the decision of which model to deploy is made largely from traditional benchmarks that rank candidates by capability, their accuracy on reasoning, mathematics, and tool use.

Capability, however, is not reliability. A model that ranks well on a capability benchmark can still fail the operational requirements of an edge deployment. Its latency tail can overrun a real-time budget, its output can drift across repeated runs or across hardware builds, its accuracy can be eroded by thermal and power limits, and its stated confidence can be badly miscalibrated. On an edge device, these failures depend as much on the hardware and software substrate as on the model itself. The gap between capability and reliability is not new. Zhou et al.~\cite{zhou2024nature} find that larger and more instructable models do not become correspondingly more reliable, and Rahman et al.~\cite{realworldcode2025} measure a wide gap between benchmark scores and real-world performance. These studies look at how the models behave, and they focus on language models running in cloud environments. They do not measure what happens when the same model runs under the thermal, energy, and numerical constraints of an edge device.

Three lines of research each address part of this problem, but no single framework combines all three. Capability benchmarks such as HELM and the Berkeley Function Calling Leaderboard \cite{helm2023,bfcl2025} measure what a model can do, on cloud hardware, but do not consider how it behaves on an edge device. Edge-LLM systems studies do characterize on-device inference, but their reliability lens is efficiency. They report mean latency, power, and energy for models on Jetson-class GPUs \cite{edgereasoning2025,sustainedload2026} rather than tail latency, run-to-run output stability, thermal effects on correctness, or calibration. Holistic ML-reliability frameworks define a composite reliability score across several properties, including calibration \cite{holisticml2023}, but they assume a fixed software setting with no hardware, thermal, or energy surface, and no agentic workload. No prior framework is at once grounded in real edge silicon, deployment-aware, and multi-dimensional across the reliability properties that an edge deployment depends on.

We present LegitOnEdge, a benchmark that measures the reliability of an agentic LLM on the edge device, not just the model in isolation. Prior on-device language model work targets one application at a time, from clinical chart summarization \cite{legitedge_conf_2025} to medical assistance \cite{medaide2024} and robot navigation \cite{atlasv2_2025}, while capability benchmarks such as HELM \cite{helm2023} score models on server hardware. LegitOnEdge instead characterizes reliability itself, on the deployment device and independent of any single application. It measures five reliability properties on the device under test: latency-tail behavior, throughput stability, energy per correct answer, thermal effect on output stability, and calibration. It combines the three systems dimensions, latency, throughput, and energy, into a reliability composite that, in our evaluation, showed no detectable association with capability. Output stability and calibration are reported separately, as two diagnostic dimensions. Different deployments have different priorities, a drone weighting the latency tail and a battery-powered sensor weighting energy. LegitOnEdge re-weights the composite to match, scoring each configuration under three named deployment scenarios, \textit{balanced}, \textit{latency-critical}, and \textit{energy-constrained}, and reporting a Reliability Card catered to the deployment at hand. LegitOnEdge runs in two modes, a 30-minute \emph{standard} mode and a 5-minute \emph{mega-quick} subset for fast screening.

We use LegitOnEdge to characterize five instruction-tuned models of 3.8--8\,B parameters at 4-bit quantization, including two agentic fine-tuned models, across two edge tiers, an NVIDIA Jetson Orin Nano and a DGX Spark, on four workloads, namely mathematics, reasoning, single-call tool use, and multi-step tool use with step-level failure accounting. Two results stand out. First, the same model with identical weights behaves differently from one device to another: it can complete about half its multi-step agentic tasks on one tier yet almost none on the other at near-identical single-turn capability, its outputs diverge across the two devices' builds, its energy per correct answer differs between tiers, and its stated confidence is severely miscalibrated. In these configurations the substrate, not the leaderboard score, governed these properties. Second, the five-minute mega-quick mode reproduces the standard estimate of median-latency reliability closely enough to triage it in minutes, though it does not replace a full run. Together these show that capability benchmarking is necessary but not sufficient for edge deployment, because the substrate decides several of the properties a deployment depends on.

This paper makes the following contributions.
\begin{itemize}
  \item We proposed LegitOnEdge, a deployment-aware reliability benchmark that scores an agentic LLM together with its edge device. It combines three systems dimensions into a composite that showed no detectable association with capability, reports calibration and output stability as two diagnostic dimensions, re-weights the composite under three named deployment scenarios, and reports a per-configuration Reliability Card. It also scores multi-step agentic tool use, a 24-task sandbox, as a separate axis with step-level failure accounting, and we provide the full code and data as supplementary material with this submission (Sections~\ref{sec:framework}, \ref{sec:method}).
  \item We designed a five-minute mega-quick mode that triages median-latency reliability for a given model-and-device pairing in minutes rather than a full run (Section~\ref{sec:h2}).
  \item We used two real edge devices, an NVIDIA Jetson Orin Nano and a DGX Spark, to validate the benchmark and show that capability did not reliably predict several substrate-dependent reliability properties: identical weights drop phi-3.5 from 0.54 to 0.04 multi-step agentic task success across the two devices, outputs are only 0--26\% byte-identical across builds, whole-board energy differs two-fold while the compute rail is near parity, and confidence is severely miscalibrated with ECE up to 1.00, none of which a capability leaderboard predicted (Section~\ref{sec:results}).
\end{itemize}

\section{Related work}
\label{sec:related}

\subsection{Capability benchmarking and calibration}
Most large-model evaluation asks what a model can do. Capability benchmarks score a model on curated tasks, for example reasoning, knowledge, coding, and tool use, and rank models by accuracy. Holistic Evaluation of Language Models (HELM) is representative, running models across dozens of scenarios and reporting accuracy together with secondary properties such as robustness, fairness, and calibration \cite{helm2023}. Task-specific leaderboards narrow the target, for example the Berkeley Function Calling Leaderboard (BFCL), which scores how accurately a model calls the right tools \cite{bfcl2025}. We adopt BFCL as our tool-use workload. Calibration is a different question: not whether an answer is correct but whether the model's confidence matches its accuracy. Guo et al.~\cite{guo2017calibration} introduced expected calibration error as the standard summary of that mismatch, and Geng et al.~\cite{llmcalibsurvey2024} survey how it and related confidence measures behave for language models. These methods measure what a model can do, and how well it knows when it is right, on server-class hardware. They do not measure how the same model behaves under the latency, thermal, energy, and numerical constraints of an edge device, which is the gap this paper addresses.

\subsection{From benchmark score to deployment behavior}
A growing body of work observes that capability and reliability can diverge. Zhou et al.~\cite{zhou2024nature} report that larger and more instructable models do not become correspondingly more reliable, and Rahman et al.~\cite{realworldcode2025} find real-world class-level code-generation success rates far below synthetic-benchmark scores. Several recent analyses make the point directly, proposing a reliability science for long-horizon agents~\cite{reliabilitysci2026} and questioning the robustness of benchmark-based evaluation~\cite{benchrobust2025}. The broader trustworthiness and safety literature frames the same gap, benchmarking the trustworthiness of leading models as a property distinct from capability~\cite{trustllm2024} and cataloguing the open challenges in assuring the safety of capable systems~\cite{anwar2024foundational}. We take the existence of this divergence as established rather than as our contribution. These studies are behavioral and cloud-centric: they characterize what models output, not how a fixed model behaves on specific edge silicon. LegitOnEdge measures capability and reliability on real hardware, and Section~\ref{sec:results} reports how they relate.

\subsection{On-device and edge LLM inference}
A systems literature characterizes LLM inference on edge accelerators. EdgeReasoning profiles latency-accuracy trade-offs for reasoning models on edge GPUs \cite{edgereasoning2025}. Studies of inference under sustained load \cite{sustainedload2026} and of quantized energy-accuracy-latency trade-offs \cite{toiot2026} extend this to longer runs and quantization, and a supporting cluster measures performance, power, and DVFS scaling on edge accelerators \cite{paise2025,camel2025,dvfs2025}. These studies, like ours, characterize a single-stream batch-1 serving regime, leaving continuous batching and speculative decoding \cite{kwon2023pagedattention} unaddressed. The post-training quantization literature, including GPTQ \cite{frantar2023gptq} and AWQ \cite{lin2024awq}, characterizes trade-offs across bit-widths. LegitOnEdge fixes Q4\_K\_M on both tiers so that the hardware contrast is clean. A recent mechanistic literature explains cross-build output divergence as floating-point non-associativity in kernel reduction paths \cite{nondeterminism2025}, the context for our cross-build finding (Section~\ref{sec:results}). These studies measure efficiency, namely mean latency, power, and energy, not the reliability properties LegitOnEdge adds on the same hardware: tail latency, output stability across runs and builds, the thermal regime's effect on correctness, calibration, and a deployment-aware score that combines them.

\subsection{Reliability engineering for machine-learning systems}
Reliability has been formalized for ML in several traditions. Corso et al.~\cite{holisticml2023} provide the closest conceptual precedent to our composite, a holistic assessment that scores ML reliability across several properties including calibration. Yin et al.~\cite{tse2024vuln} evaluate open-source LLMs on a software task in a multitask protocol, and a longer line treats reliability through systematic testing of deep networks \cite{testingdnn}. Thermal effects have been studied as a performance-loss problem for CPU vision inference \cite{thermalthrottle2020}, and energy has an established measurement-methodology literature \cite{energyeff2023sec,strubell2019}, alongside reproducibility checklists for ML research \cite{pineau2021,reforms2024}. None of these combine an edge-hardware substrate with a thermal, energy, and stability surface for agentic LLMs: the holistic composite assumes no hardware, thermal throttling is framed as lost throughput rather than as a reliability dimension that can change a model's output, and the reproducibility work is generic. LegitOnEdge extends holistic ML reliability onto the edge-systems failure surface, treats the thermal regime as a first-class reliability dimension, and instruments energy directly rather than relying on self-reported figures.

\begin{table*}[t]
  \centering
  \caption{Where LegitOnEdge sits relative to the three adjacent literatures.}
  \label{tab:comparison}
  \begin{tabular}{l cccc}
    \toprule
     & Capability & Edge-LLM & Holistic ML & \\
    Property & benchmarks & systems & reliability & \textbf{LegitOnEdge} \\
     & (HELM, BFCL) & (EdgeReasoning, ToIoT) & (\cite{holisticml2023}) & \\
    \midrule
    Reliability under edge operation        & no  & partial (latency, energy means) & no (no hardware)        & \textbf{yes (3 systems, 2 diagnostic)} \\
    Tail / thermal stability / calibration  & no  & no                              & calibration only        & \textbf{yes} \\
    Real edge silicon (Jetson, Spark)       & no  & yes                             & no                      & \textbf{yes} \\
    Deployment-aware composite           & no  & no                              & composite, no scenarios  & \textbf{yes (3 scenarios)} \\
    Mega-quick fast deployment screen        & no  & no                              & no                      & \textbf{yes} \\
    \bottomrule
  \end{tabular}
\end{table*}

Table~\ref{tab:comparison} places LegitOnEdge against the three adjacent literatures, each of which covers part of the problem. What is new is the combination: a deployment-aware, multi-dimensional reliability characterization on real edge silicon, with a separate step-level agentic axis and a fast deployment screen. The contribution is how we separate capability and reliability and measure their relationship.

\section{The LegitOnEdge framework}
\label{sec:framework}

\begin{table}[t]
\centering
\small
\textbf{Nomenclature}\par\smallskip
\renewcommand{\arraystretch}{1.1}
\begin{tabularx}{\columnwidth}{@{}lX@{}}
\toprule
\textbf{Notation} & \textbf{Definition} \\
\midrule
$s_i$, $w_i$ & Reliability score and scenario weight for systems dimension $i$. \\
$p_{50}$, $p_{99}$ & Median and 99th-percentile per-prompt latency. \\
$\tau_{\mathrm{lat}}$, $\tau_{\mathrm{thr}}$, $\tau_{\mathrm{ener}}$ & Reference values for latency, throughput degradation, and energy: $60$\,s, $0.05$\,tok\,s$^{-1}$min$^{-1}$, and $2000$\,J. \\
$R(\tau)$ & Probability that a task completes within latency threshold $\tau$. \\
$d$, $D$ & Thermal output drift and modal-match rate across repeated generations, with output stability $1-d$. \\
$E_{\mathrm{pc}}$ & Energy consumed per correct answer. \\
$\mathrm{Rel}$ & Reliability composite over the three systems dimensions. \\
$c$, $r$ & Task accuracy and its Pearson correlation with $\mathrm{Rel}$. \\
$B$, $n$ & Number of bootstrap resamples and prompts per evaluation cell. \\
\midrule
Cell & One model--tier--workload combination. \\
Reliability Card & Per-cell, multi-level reliability report. \\
ECE & Expected Calibration Error. \\
MAXN & Jetson maximum-power thermal regime with pinned clocks. \\
SLA & Service-level agreement, used as the latency reference. \\
\bottomrule
\end{tabularx}
\end{table}

LegitOnEdge starts from a practical question: if you run a given model on a given edge device for a given task, how reliable will it be? The framework answers that by direct measurement, one configuration at a time. We call a single combination of model, hardware tier, and workload a \emph{cell}, and LegitOnEdge measures the reliability of one cell as it runs on the real target device. It needs nothing but the deployed model: it sends prompts the way an ordinary application would and measures what comes back, with no access to the model's weights or token probabilities.

For each cell the framework reports reliability at several levels of detail, collected on one screen as the Reliability Card of Fig.~\ref{fig:card}. It measures five reliability properties on $[0,1]$, where $1$ is ideal. Three are directly measured systems behaviors, the latency tail, throughput stability, and energy, and their scenario-weighted geometric mean is the \emph{reliability composite}. The other two, output stability and calibration, we measure but report as two diagnostic dimensions rather than fold into the composite, because in this study one was never activated and the other mirrors accuracy, as the next subsection makes concrete. The composite excludes capability, and Section~\ref{sec:results} finds no detectable association between the two. For a practitioner choosing a configuration, the Card sets the composite beside capability and the two diagnostic dimensions, rather than collapsing them into one number. Figure~\ref{fig:perdim} shows the per-cell breakdown, and the next three subsections define the dimensions, the composite, and the scenarios.

\subsection{Three systems dimensions and two diagnostic dimensions}
\label{subsec:dims}

Each property targets one reliability behavior of edge inference and maps a raw metric to $[0,1]$, where $1$ is ideal. The normalization bounds are defined in Section~\ref{sec:method}. The first three form the reliability composite, and the last two are reported alongside it.

\textbf{Latency tail and task-completion reliability.} The 99th-percentile per-prompt latency $p_{99}$, normalized against a service-level reference $\tau_{\mathrm{lat}}=60$\,s:
    \begin{equation}
      s_{\mathrm{lat}} = \mathrm{clip}_{[0,1]}\!\left(1 - \frac{p_{99}}{2\,\tau_{\mathrm{lat}}}\right).
      \label{eq:lat}
    \end{equation}
    The score is $1$ at zero latency, $0.5$ at the reference, and $0$ at twice the reference. The same per-prompt latencies yield a complementary empirical reliability function $R(\tau) = \Pr[\text{latency} \le \tau]$, which treats prompt completion within $\tau$ as success and exceedance as failure, the classical reliability formulation for on-demand systems, and we report $R(\tau_{\mathrm{lat}})$ alongside $s_{\mathrm{lat}}$ in Section~\ref{sec:results}. We score the tail rather than the mean because a real-time agent fails on its worst responses, not its average ones.

\textbf{Throughput stability.} The slope of decode throughput in tokens per second over the sustained run. A non-negative slope scores $1$, and a declining slope is penalized against a reference $\tau_{\mathrm{thr}}=0.05$\,tokens\,s$^{-1}$\,min$^{-1}$:
    \begin{equation}
      s_{\mathrm{thr}} =
        \begin{cases}
          1, & \text{slope} \ge 0,\\[2pt]
          \mathrm{clip}_{[0,1]}\!\left(1 - \dfrac{|\text{slope}|}{\tau_{\mathrm{thr}}}\right), & \text{slope} < 0.
        \end{cases}
      \label{eq:thr}
    \end{equation}
    This catches a model that runs fast at first but slows as the device heats up under load, which a single throughput reading would miss.

\textbf{Energy.} Energy per correct answer $E_{\mathrm{pc}}$, meaning the measured energy divided by the number of correct responses, normalized against $\tau_{\mathrm{ener}}=2000$\,J:
    \begin{equation}
      s_{\mathrm{ener}} = \mathrm{clip}_{[0,1]}\!\left(1 - \frac{E_{\mathrm{pc}}}{2\,\tau_{\mathrm{ener}}}\right).
      \label{eq:ener}
    \end{equation}
    Normalizing by correct answers, rather than by token or by request, charges the cost of wrong answers to the cell that produced them. On battery- or thermally-limited hardware, energy per correct answer is what bounds how long a deployment can keep running. The per-correct denominator carries a faint accuracy signal, but the composite shows no detectable association with capability all the same (Section~\ref{sec:results}).

These three systems dimensions form the reliability composite. The remaining two properties we measure but report as \emph{diagnostic dimensions}, because in this study neither behaves like a clean composite dimension.

\textbf{Output stability (diagnostic dimension).} The fraction of prompts whose output changes between two thermal regimes, a maximum-power one called MAXN and a naturally throttled one, is the drift $d$, with $s_{\mathrm{os}} = 1 - d$. We report it as a diagnostic rather than a composite term because our workload never drove the device into throttling and the actively cooled Spark has a single operating point (Section~\ref{sec:results}), so a near-$1$ score here marks an unstressed regime, not a passed stress test. A heavier thermal-stress workload would activate it. What our measurement does establish is within-session determinism, which held at $D \approx 1$.

\textbf{Calibration (diagnostic dimension).} One minus the expected calibration error, $s_{\mathrm{cal}} = 1 - \mathrm{ECE}$, computed from the model's verbalized confidence because token log-probabilities are unavailable from the Ollama runtime (Section~\ref{sec:method}). A score of $1$ is perfect calibration. We report it separately rather than in the composite because, under the uniform near-certain confidence these models emit, $1-\mathrm{ECE}$ closely tracks accuracy (Section~\ref{sec:results}), so folding it in would smuggle capability back into a score meant to exclude it. A deployer reads it as a trustworthiness gate, to decide when to trust an answer or fall back to a human, and it is what flags the confidently wrong model.

These properties share a common failure semantics. We take a single agent request as the unit of service and a service failure as a request not answered within its latency budget, the event whose probability the reliability function $R(\tau)=\Pr[\text{latency}\le\tau]$ measures directly. The others are failure modes of that same request: a throughput collapse degrades it, an energy overrun bounds how long the device can keep serving it, a thermal-induced output change alters it, and a miscalibrated confidence makes the agent act on a wrong answer it should have deferred. This is a snapshot over the evaluation window rather than a mission-time analysis (Section~\ref{sec:discussion}).

\subsection{Reliability composite}
\label{subsec:composite}

The \emph{reliability composite} asks how dependable a cell is on the systems dimensions it runs on. It is a weighted geometric mean of the three systems dimensions, with capability and the two diagnostic dimensions left out:
\begin{equation}
  \mathrm{Rel}(\mathbf{s},\mathbf{w}) = \exp\!\left(\frac{\sum_i w_i \ln s_i}{\sum_i w_i}\right),
  \label{eq:composite}
\end{equation}
where $s_i$ and $w_i$ are the dimension scores and scenario weights and the index $i$ runs over the three systems dimensions $\{\mathrm{lat},\mathrm{thr},\mathrm{ener}\}$. Scores are floored at $\epsilon=10^{-6}$ before the logarithm, so a zeroed dimension yields a small positive composite rather than an undefined one. The composite excludes raw capability, and because calibration, the one reading that tracks accuracy, is also kept out, it shows no detectable association with capability (Section~\ref{sec:results}). We use a geometric mean rather than an average so that a near-zero score on any one dimension pulls the whole composite toward zero: reliability does not compensate, and a cell whose energy collapses or whose latency tail blows out is not dependable however well it does elsewhere, which an arithmetic mean would hide.

We deliberately do not collapse the composite, capability, and the two diagnostic dimensions into a single deployability scalar. Calibration is entangled with accuracy under our elicitation, and output stability was never stress-tested, so multiplying them into one number would present unvalidated terms as if measured. The Reliability Card instead reports them side by side, the systems composite, capability, the calibration gate, the output-stability status, and multi-step agentic success, which is what a deployer actually needs to make the call.

\subsection{Deployment scenarios}
\label{subsec:profiles}

Different edge deployments weight the three systems dimensions in different proportions. A drone weights the latency tail, a battery-powered sensor weights energy, while a clinical assistant additionally reads the calibration dimension as a hard trustworthiness gate. A single fixed weighting would mis-rank cells for most users, so the composite takes its weights from a deployment scenario, a weight vector over the three systems dimensions supplied to Eq.~\eqref{eq:composite}. To demonstrate the effect, we use three example scenarios, listed in Table~\ref{tab:profiles}. Scenarios live in a configuration file, so a practitioner can declare a custom weighting without changing code.

\begin{table}[t]
  \centering
  \caption{The three example deployment scenarios and the weights each supplies to the reliability composite (Eq.~\eqref{eq:composite}). Balanced weights the three systems dimensions equally, latency-critical favors the latency tail, and energy-constrained favors energy.}
  \label{tab:profiles}
  \begin{tabular}{l ccc}
    \toprule
    Scenario & lat. & thr. & energy \\
    \midrule
    \textit{balanced}           & 0.33 & 0.33 & 0.33 \\
    \textit{latency-critical}    & 0.60 & 0.20 & 0.20 \\
    \textit{energy-constrained}  & 0.20 & 0.20 & 0.60 \\
    \bottomrule
  \end{tabular}
\end{table}

\begin{figure}[t]
  \centering
  \includegraphics[width=\columnwidth]{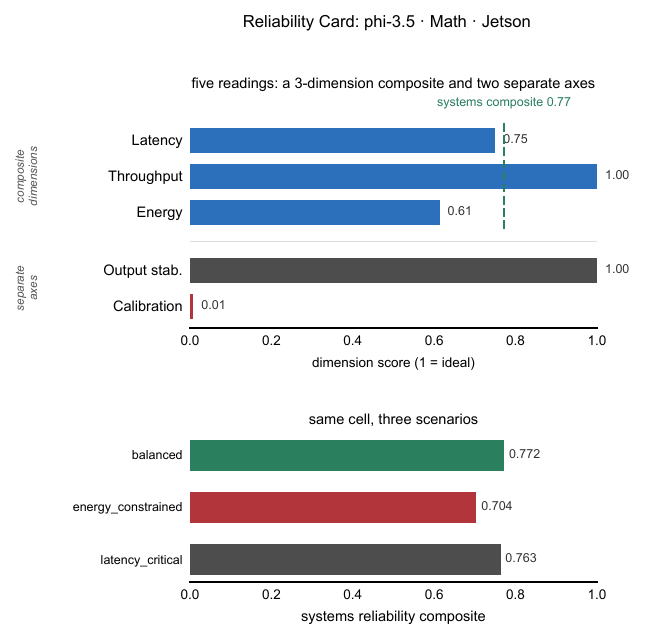}
  \caption{A Reliability Card, our framework's one-screen view of how a model behaves on its deployed device, for the phi-3.5 math cell on the Jetson. The top panel reads at a glance: the cell is dependable on the three systems dimensions, with a balanced reliability composite of $0.77$, yet its calibration, plotted as a separate trustworthiness dimension, collapses to near zero, so the model is confidently wrong and a deployer should gate or defer rather than trust it. The bottom panel re-scores the systems composite under the three scenarios, all between $0.70$ and $0.77$ because the systems dimensions are uniformly strong, so what the deployment weights shifts the score only modestly while the calibration dimension stays the deciding red flag.}
  \label{fig:card}
\end{figure}

Two effects follow that a capability leaderboard cannot reproduce. First, the same cell re-ranks as the scenario changes, since a cell can be strong on latency yet weak on energy, and different scenarios weight those differently. Second, under a fixed scenario the reliability ordering can depart from the capability ordering, and the hardware tier can decide it, so the most capable model is not always the most reliable deployment. Capability does not decide the ranking. The latency tail, energy, and the substrate do. This is capability and reliability coming apart in practice, and the Reliability Card (Fig.~\ref{fig:card}) makes it visible to a deployer. Section~\ref{sec:results} reports where this happens in our measurements.

\subsection{Test-mode architecture}
\label{subsec:modes}

A full evaluation is slow, and a deployer often wants a first answer before committing a device to a model. The framework therefore runs in two test modes. The standard mode evaluates the full prompt set per workload and takes about $30$ minutes per cell on the Spark, longer on the slower Jetson. The mega-quick mode evaluates a fixed subset of the prompts in about $5$ minutes per cell on the Spark, as a deployment-time screen. Both modes feed the same normalization and composite stages, so a mega-quick Reliability Card can be read on the same scale as a standard one, and the only question is how much the subset gives up. Section~\ref{sec:h2} reports how closely it tracks the full run, and where the agreement breaks down.

\section{Methodology}
\label{sec:method}

This section describes how each cell is measured. Every cell shares the same workloads, decoding settings, and instruments, so that only the model and the hardware vary across cells. We cover the four workloads and their scoring, the decoding and runtime configuration, the on-device instruments behind the five reliability properties, the two thermal regimes on the Jetson, and the statistical treatment of the per-cell results.

\subsection{Workloads}
\label{subsec:workloads}

We use four workloads, each pinned to a fixed sample so that every run draws identical prompts. Three are established public benchmarks and the fourth is the on-device sandbox described below. \emph{Math} is a $200$-prompt sample of \textbf{GSM-Hard} \cite{gsmhard2023}, whose large operands stress arithmetic. \emph{Reasoning} is a $201$-prompt sample from three \textbf{BIG-Bench-Hard} \cite{bbh2022} subtasks covering logical deduction, state tracking, and navigation. \emph{Single-call tool use} is the live-simple split of the \textbf{Berkeley Function Calling Leaderboard} \cite{bfcl2025}, the one split with complete ground-truth coverage.

The fourth, \emph{multi-step tool use}, is a test we designed ourselves to probe agentic behavior that single-call tasks cannot reach: holding state across turns, selecting among tools, and knowing when not to act. We could not reuse a public benchmark, because the official BFCL multi-turn suite needs a stateful execution backend that does not run self-contained on the device under test, so we built a local sandbox that keeps grading deterministic and on-device. The sandbox gives the model a note store and an integer ledger to act on, together with two decoy tools that never change state, and each task is a short dialogue that requires several dependent tool calls. Three task types isolate distinct failure modes:
\begin{itemize}
\item Base tasks follow the intended path, testing whether the model chains dependent calls correctly and stops once the goal state is reached.
\item Missing-function tasks omit a required tool, so the correct behavior is to withhold the call rather than invent one.
\item Missing-parameter tasks reveal a needed argument only in a later turn, testing whether the model waits instead of guessing.
\end{itemize}
A task is scored correct when the final sandbox state matches the target and the model halts on its own. Grading each turn against its expected state yields three reliability metrics, the task-success rate, the turn-failure rate micro-averaged over turns, and the non-termination rate, the fraction of tasks still issuing calls at the per-turn budget.

\subsection{Decoding and runtime configuration}
\label{subsec:config}

Every cell is generated with the same decoding and runtime settings, so that a difference between cells or between tiers reflects the model and the substrate rather than the sampler. Decoding is greedy at temperature $0$ with the random seed fixed at $42$, the top-$p$ and top-$k$ samplers left at the runtime default, a generation cap of $512$ new tokens, and a context window left at each model's native size, $4096$ tokens for phi-3.5 and $8192$ for the other four. All five models are served at 4-bit Q4\_K\_M quantization on both tiers through the Ollama runtime, version 0.21.0 on the Spark and 0.9.6 on the Jetson, with a $300$\,s per-call wall-clock timeout, so the settings that vary by design are the inference-server build and the GPU rather than the sampler or the numerical format. Per cell, the standard mode draws $200$ math, $201$ reasoning, $100$ single-call tool-use, and $24$ multi-step prompts, and the mega-quick mode draws $17$, $17$, $16$, and $8$.

\subsection{Measurement}
\label{subsec:measurement}

For every prompt we record end-to-end latency and decode throughput, and we summarize latency by its median and 99th percentile and throughput by the slope of tokens per second over the run. Energy comes from each tier's on-device power instrument, tegrastats on the Jetson and nvidia-smi on the Spark. The two read different power domains, whole-board on the Jetson and GPU-only on the Spark, a boundary difference characterized and bounded in Section~\ref{sec:results}. Both instruments are sampled at $100$\,ms and energy is the time-weighted power integral per prompt, computed identically on the two tiers. Reported energy is this measurement divided by the number of correct answers.

Calibration is measured from a verbalized confidence. Each prompt asks the model to end with a line stating its confidence as a percentage. We parse that line and bin it against correctness in ten equal-width bins to compute the expected calibration error \cite{guo2017calibration}. Verbalized-confidence elicitation is the approach advocated by Tian et al.\ \cite{tian2023calibration} when log-probabilities are unavailable, and Xiong et al.\ \cite{xiong2024uncertainty} document the overconfidence pattern this method can surface in instruction-tuned models. Token log-probabilities are not exposed by the Ollama runtime on either tier, so verbalized confidence is used, a weaker calibration signal than log-probabilities. The resulting ECE reflects the gap between stated confidence and actual accuracy under this elicitation scheme. Because the confidence line can leak into a tail-based grader, every answer is re-scored after the confidence line is stripped, and the stripped score is the one we report.

Determinism is measured from five repeated generations per prompt, summarized per cell by the modal-match rate, denoted $D$ and defined as the fraction of repeats equal to the per-prompt modal output, and by the score-flip rate, the fraction of prompts whose binary score is not constant across repeats.

\subsection{Thermal regimes}
\label{subsec:regimes}

The Jetson is measured in two thermal regimes. In the MAXN regime the device runs at its maximum power model with its clocks pinned to their ceiling. In the naturally throttled regime it stays in the same power model but leaves the clocks unpinned, so the governor scales them under load and thermal pressure. The throttled regime is therefore a naturally occurring steady state, not a different power cap. We planned a separate thermal-stress soak, meaning long generations with no idle gap after a twenty-minute preamble, behind a pilot gate that required a sustained on-die temperature of at least $82\,^{\circ}$C. The pilot did not reach the gate: the Jetson peaked at $74$ to $75\,^{\circ}$C under continuous load, so the soak was not run. The output-stability dimension instead rests on the paired MAXN-versus-throttled comparison and the repeated-generation determinism measurement. The DGX Spark is actively cooled and has no naturally throttled regime, so it is measured at its single operating point.

\subsection{Statistical analysis}
\label{subsec:stats}

We report bootstrap $95\%$ confidence intervals with $B = 10{,}000$ resamples on every per-cell scalar, a block bootstrap with block size ten for the tail-latency statistics, the block sized to span the autocorrelation of consecutive prompts, and Holm--Bonferroni correction across cells whenever we report per-cell significance. The composite normalization bounds of Section~\ref{sec:framework} were fixed before data collection.

Four analyses are scoped more narrowly than the full grid, for the reasons given here. First, the single-call tool-use axis is excluded from capability-dependent analyses because it measured prompt-format elicitation rather than tool-use capability, with the multi-step workload serving as the live tool-use axis (Section~\ref{sec:results}). Second, the paired MAXN-versus-throttled tests of output stability and of calibration are computed on the Jetson math and reasoning cells, because only the Jetson has two thermal regimes. Third, the capability-reliability analysis is computed on the twenty cross-tier math and reasoning cells rather than all forty. Fourth, the mega-quick to standard agreement is reported for the three scalars wired identically in both modes, namely capability, median latency, and tail latency, rather than all five reliability properties, and it was established on the original three models and not re-estimated after the model-set expansion (Section~\ref{sec:h2}). Extending it to the remaining dimensions and the expanded model set is future work (Section~\ref{sec:discussion}).

\subsection{Test modes and mega-quick subsetting}
\label{subsec:subsetting}

Each cell is run in two modes that share the same measurement and scoring pipeline. The standard mode evaluates the full pinned prompt set, about $500$ prompts per cell, and the mega-quick mode a fixed subset of about $50$. Per-cell wall time is hardware-bound: on the Spark a standard cell takes on the order of $30$ minutes and a mega-quick cell about $5$, while the roughly ten-times-slower Jetson takes two to three hours per standard math or reasoning cell, so its original three-model standard campaign ran about $13.7$ hours. Because the mega-quick subset is fixed by seed and size, its estimate is a deterministic function of the pinned configuration, and Section~\ref{sec:h2} quantifies how closely it reproduces the standard estimate.

\section{Experimental design}
\label{sec:design}

\subsection{Cells and configurations}
\label{subsec:cells}

The design is a full factorial of five models, two hardware tiers, and four workloads, giving forty cells. Three workloads, namely mathematics, reasoning, and single-call tool use, feed the reliability pipeline. The fourth, multi-step tool use, is scored as a separate agentic axis (Section~\ref{subsec:workloads}) and is never folded into the reliability composite. Each cell is run in both test modes, standard and mega-quick (Section~\ref{subsec:subsetting}). On the Jetson, which can be driven into a naturally throttled steady state, the standard mode is additionally run in both the MAXN and throttled regimes (Section~\ref{subsec:regimes}). The DGX Spark is actively cooled and has a single operating point. The throttled regime therefore adds measurement units for the twenty Jetson cells only, and the paired regime comparisons in this paper are computed on the Jetson.

\subsection{Models}
\label{subsec:models}

We evaluate five open-weight, instruction-tuned models that span the parameter range a current edge GPU can host (Table~\ref{tab:models}). Three are general instruction-tuned baselines: Llama-3.1-8B-Instruct \cite{llama31_2024}, Qwen-2.5-7B-Instruct \cite{qwen25_2024}, and Phi-3.5-mini-instruct \cite{phi35_2024}. Two are agentic fine-tuned models, included to test whether agentic tuning predicts agentic reliability: Hermes-3-8B \cite{hermes3_2024}, a Llama-3.1-8B fine-tuned model built for agentic use and multi-turn coherence, and Llama-3-Groq-Tool-Use-8B \cite{groqtooluse2024}, a function-calling fine-tuned model that reported $89\%$ overall accuracy on the Berkeley Function Calling Leaderboard at release. All five are served through the same Ollama tags on both tiers at 4-bit Q4\_K\_M quantization, so a cell differs from its cross-tier twin only in hardware, not in weights or numerical format, an identity that rests on the shared published tag and quantization rather than a separately verified binary hash.

\begin{table}[t]
  \centering
  \caption{The five evaluated models. All are served at Q4\_K\_M on both tiers, and the last two are agentic fine-tuned models.}
  \label{tab:models}
  \resizebox{\columnwidth}{!}{%
  \begin{tabular}{l c l}
    \toprule
    Model & Parameters & Ollama tag \\
    \midrule
    Llama-3.1-8B-Instruct  & 8\,B   & \texttt{llama3.1:8b-instruct-q4\_K\_M} \\
    Qwen-2.5-7B-Instruct   & 7\,B   & \texttt{qwen2.5:7b-instruct-q4\_K\_M} \\
    Phi-3.5-mini-instruct  & 3.8\,B & \texttt{phi3.5:3.8b-mini-instruct-q4\_K\_M} \\
    Hermes-3-8B            & 8\,B   & \texttt{hermes3:8b-llama3.1-q4\_K\_M} \\
    Llama-3-Groq-Tool-Use-8B & 8\,B & \texttt{llama3-groq-tool-use:8b-q4\_K\_M} \\
    \bottomrule
  \end{tabular}}
\end{table}

\subsection{Hardware tiers}
\label{subsec:tiers}

\begin{figure}[t]
  \centering
  \includegraphics[width=\columnwidth]{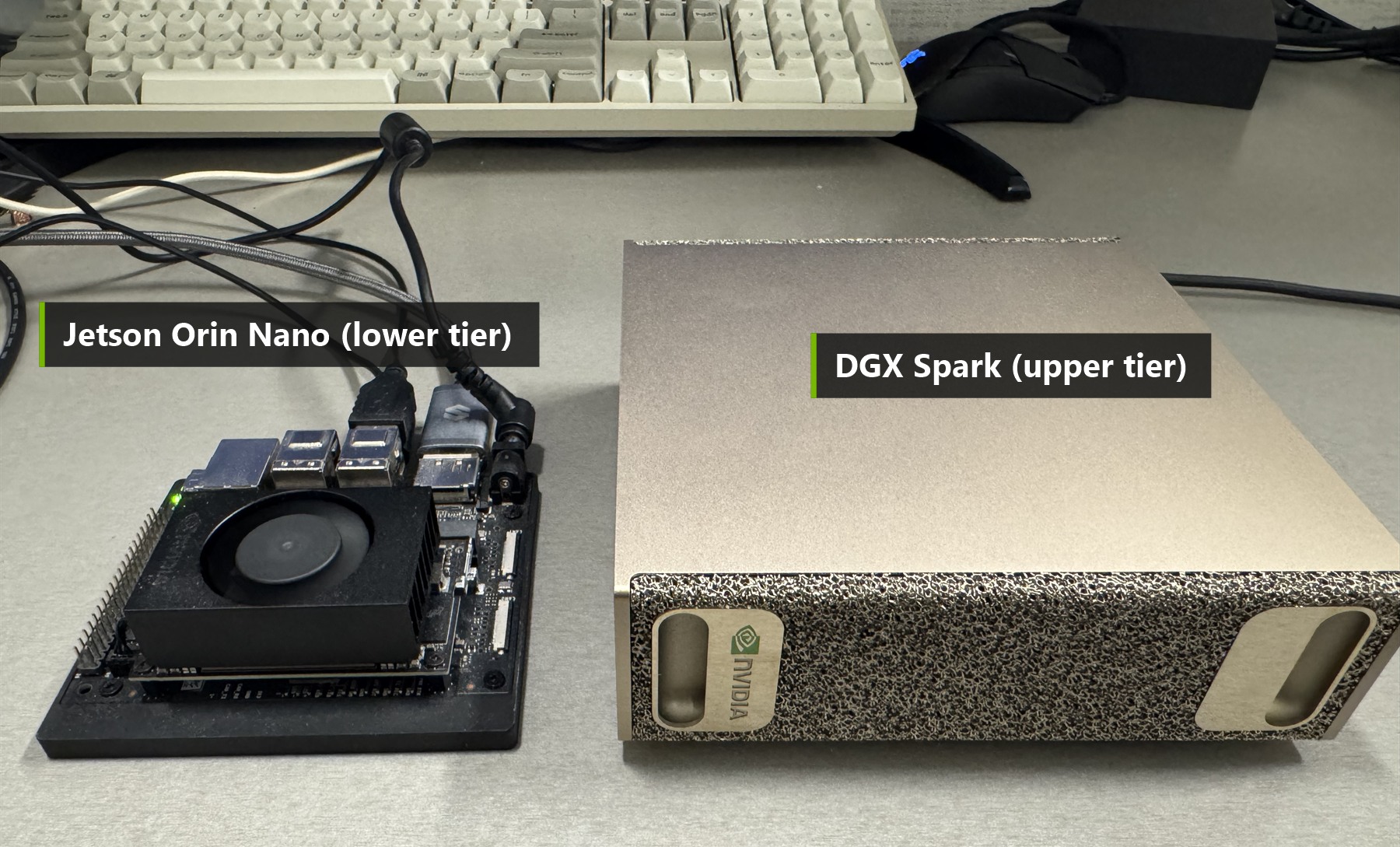}
  \caption{The two hardware tiers under test, on the bench. Left, the NVIDIA Jetson Orin Nano embedded module, the lower tier. Right, the larger NVIDIA DGX Spark, a Grace-Blackwell desktop system, the upper tier. The same model and weights run on both, yet several reliability properties differ between the two substrates (Section~\ref{sec:results}).}
  \label{fig:setup}
\end{figure}

The two tiers represent two points on the edge hardware-capacity scale (Fig.~\ref{fig:setup}). The lower tier is an NVIDIA Jetson Orin Nano Super (8\,GB, JetPack 6.2, L4T R36.4.4), an embedded module typical of on-device deployment, running Ollama on an aarch64 Tegra build of the inference library. The upper tier is an NVIDIA DGX Spark (GB10, aarch64), a Grace-Blackwell desktop system, running Ollama on a Blackwell-class CUDA build. Both serve the identical model tags at the identical quantization, so the tier dimension isolates hardware capacity and its associated software build. Both are aarch64, so the cross-build analysis (Section~\ref{sec:results}) contrasts GPU architecture and inference-library build, not instruction set.

\section{Results}
\label{sec:results}

\begin{figure}[t]
  \centering
  \includegraphics[width=\columnwidth]{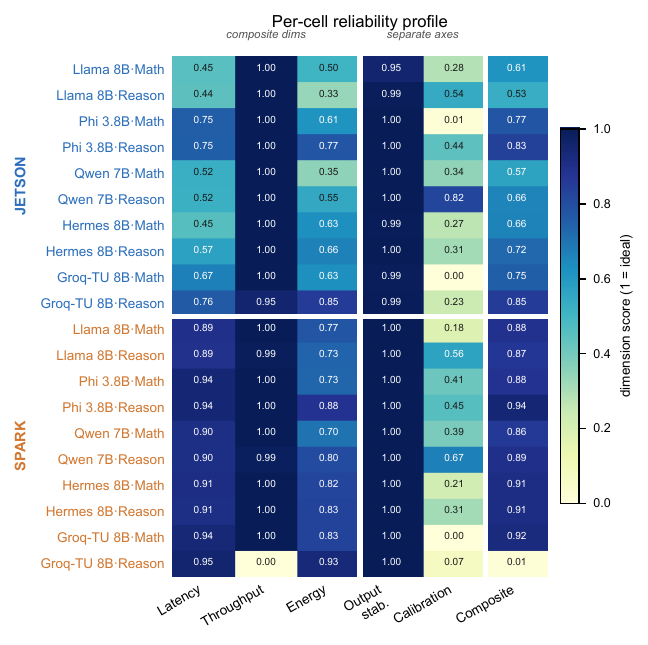}
  \caption{Per-cell reliability profile. Each of the twenty math and reasoning cells, Jetson block then Spark over five models, is scored on the three systems dimensions latency, throughput, and energy, on the two diagnostic dimensions output stability and calibration, and on the \textit{balanced} systems composite, where $1$ is ideal. Throughput and output stability sit near $1$ for almost every cell, the latter because the thermal stressor never activated (Section~\ref{subsec:thermal}), so latency and energy carry the composite while calibration carries the trustworthiness signal on its own dimension. The one cell whose composite floors, groq-tool-use reasoning on the Spark at $0.010$, does so through the throughput-slope anchor, not a real failure (Section~\ref{subsec:h3}). Capability is plotted separately in Fig.~\ref{fig:scatter}. Systems-dimension scores come from the standard run, and the calibration dimension from the mega-quick confidence run.}
  \label{fig:perdim}
\end{figure}

We characterized all forty cells of the Section~\ref{sec:design} design, five models by two tiers by four workloads, in the standard mode, with a five-repeat mega-quick run per cell for the determinism and calibration dimensions and, on the Jetson, the standard mode in both thermal regimes. Figure~\ref{fig:perdim} summarizes the three systems dimensions and the two diagnostic dimensions per cell. Unless stated otherwise, statistics use bootstrap confidence intervals with $B = 10{,}000$ resamples and Holm--Bonferroni correction across cells (Section~\ref{sec:method}). Single-call tool use gave no usable signal: under the standard prompt every model answered in prose instead of calling a function, so its score reflects prompt wording, not tool-use skill. We exclude it and rely on the multi-step tasks of Section~\ref{subsec:agentic} for tool-use evidence.

\subsection{Task-completion reliability is tier-dependent}
\label{subsec:rfunction}

\begin{figure}[t]
  \centering
  \includegraphics[width=\columnwidth]{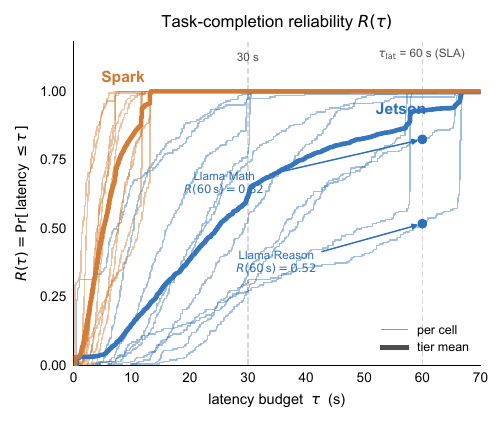}
  \caption{Empirical task-completion reliability $R(\tau) = \Pr[\text{latency} \le \tau]$ for the twenty math and reasoning cells, five models by two tiers by two workloads, computed on the standard run of 200 math or 201 reasoning prompts per cell. Each thin curve is one cell colored by its tier, Jetson in blue and Spark in orange, and each thick curve is that tier's mean over its ten cells. Latency is end-to-end wall-clock time per prompt. Completing a prompt within the latency budget $\tau$ is a success and an exceedance is a failure, so $R(\tau)$ is the classical reliability function for an on-demand workload. Every Spark cell reaches $R = 1$ by about $14$\,s, meeting the $\tau_{\mathrm{lat}} = 60$\,s SLA on every prompt, so the Spark curves stack at the upper left. The Jetson cells fan out across the budget, and the two labeled llama-3.1 cells are the slowest, reasoning at $R(60\,\text{s}) = 0.52$ and math at $0.82$. The substrate, not the capability score, sets whether a cell meets its latency budget.}
  \label{fig:rfunction}
\end{figure}

We wanted to know whether a cell meets a real-time deadline on the device, not only whether it is accurate. We set a $60$\,s response budget, the latency reference of Section~\ref{sec:framework}, and for each cell computed the fraction of prompts finished within it, the empirical reliability function $R(\tau)$ on the standard run with end-to-end latency and bootstrap intervals at $B = 10{,}000$ (Fig.~\ref{fig:rfunction}). The two tiers split cleanly. The DGX Spark met the deadline on every prompt of all ten cells, $R = 1.000$ with every $95\%$ CI lower bound also $1.000$. The Jetson Orin Nano did not, ranging from $0.517$ (llama-3.1 reasoning, CI $[0.448, 0.587]$) to $1.000$ with a mean of $0.930$. At a tighter $30$\,s budget the spread is wider, with Spark cells still at $R = 1.000$ while Jetson cells range from $0.269$ to $0.990$. $R(\tau)$ is also necessary rather than sufficient: groq-tool-use has the best Jetson $R(\tau)$ because its responses are short, yet it fails the multi-step tasks those responses serve (Section~\ref{subsec:agentic}), so the framework pairs $R(\tau)$ with capability. The hardware, not the accuracy score, decides whether a cell meets its latency target: the same weights clear the budget on the Spark but miss it up to half the time on the Jetson.

\subsection{Outputs diverge across hardware builds}
\label{subsec:determinism}

We asked two things about reproducibility: whether a model repeats its answer when re-run, and whether it repeats it on different hardware. For the first, we generated each prompt five times at temperature zero and measured the modal-match rate $D$ and the score-flip rate. Generation was deterministic: $D$ was exactly $1.000$ for all fifteen Jetson cells, five models by three single-call workloads, and between $0.975$ and $1.000$ for the fifteen Spark cells, with a $0.000$ score-flip rate on both tiers (Fig.~S1 in the supplementary material). The two agentic fine-tuned models are at least as deterministic as the three baselines.

For the second, we paired each Jetson cell with its Spark twin by prompt index, the same seed-$42$ prompt in each build under the greedy temperature-zero decoding of Section~\ref{subsec:config}, and counted the fraction of the cell's 200 math or 201 reasoning outputs that are byte-identical, meaning the two strings are equal with no normalization of whitespace or case, a deliberately strict lower bound that counts even harmless formatting differences as divergence. This cross-build analysis covers the original three models. The text often differed, with byte-identity from $0\%$ to $26\%$: llama-3.1 reached $26.0\%$ on math and $11.4\%$ on reasoning, qwen-2.5 $19.5\%$ and $15.4\%$, and phi-3.5 $0\%$ on both (Fig.~S1). The divergence reached the score itself: on phi-3.5 reasoning, $66$ of $201$ prompts were graded differently on the two tiers, and capability differed across tiers by up to six percentage points. Both tiers are aarch64, so the instability is not an instruction-set effect, and each build is internally deterministic over the five repeats above, so it is not per-call sampling. It is a property of the build, consistent with floating-point non-associativity across GPU-kernel implementations and GGUF dequantization paths \cite{nondeterminism2025}. The two builds differ in two confounded ways, the GPU architecture, Ampere-class Orin against Blackwell-class GB10, and the inference-library version, Ollama 0.9.6 on the Jetson against 0.21.0 on the Spark, so from a single cross-build pair we cannot separate their contributions. We therefore report an existence result, cross-build byte-identity of 0--26\% on this hardware pair with score-level consequences, and leave the one-factor-at-a-time decomposition to future work (Section~\ref{sec:discussion}). For a deployer this means validation does not transfer across builds: a model checked on one inference stack can give different answers, and different grades, on another.

\subsection{The thermal regime has no measurable effect}
\label{subsec:thermal}

We wanted to know whether letting the device heat up changes its behavior. We ran the Jetson standard mode in both thermal regimes, MAXN and naturally throttled, and compared temperature, capability, and calibration across them. Sustained load never pushed it hot enough to slow its clocks: the peak on-die temperature across the ten math and reasoning cells stayed between $68.7$ and $74.9\,^{\circ}$C over both regimes, well below the roughly $83\,^{\circ}$C software-throttle reference, and no cell entered throttling (Fig.~S2 in the supplementary material). The five-model expansion strengthens this null. In the original three-model campaign the summed inference wall time even ran $0.65$\,h shorter throttled, $13.08$ against $13.73$\,h, and across the regime runs only the llama-3.1 outputs diverged, at $17$ to $39\%$ byte-identity against $100\%$ for phi and qwen: run-to-run variation confined to one model family, not clock scaling, and, as the paired comparison below shows, without effect on the score.

This is a property of the interactive text workload, not a general device property: a sustained batched or long-context load may reach the throttle point. Consistent with the absence of throttling, the regime changed neither capability nor calibration. In the expanded five-model pairing, the paired capability difference, throttled minus MAXN with bootstrap $B=10{,}000$ and Holm correction, averaged $-0.0044$ with range $[-0.050, +0.010]$. The only Holm rejection was again llama-3.1 math at $-0.050$ ($p = 0.002$), consistent with that family's run-to-run reload variation rather than with clock scaling, while the phi and qwen cells returned bit-identical outputs across regimes, $\Delta\mathrm{cap} = 0.000$. The multi-step agentic tasks were equally regime-insensitive, with the largest paired difference at $0.042$ and none significant (Section~\ref{subsec:agentic}). Calibration was regime-invariant as well: on the original grid the MAXN-minus-throttled ECE gap averaged $-0.012$, CI95 $[-0.068, +0.045]$, with no Holm-significant cell and four of six cells bit-identical, so throttling did not degrade calibration by the five percentage points one might expect. For this workload the two thermal regimes were interchangeable.

\subsection{The Jetson draws about twice the whole-board energy, near parity at the compute rail}
\label{subsec:energy}

We asked how much energy each cell spends per correct answer, and whether the tier changes it. We measured real power during the standard MAXN run, whole-board power through tegrastats on the Jetson and GPU draw through nvidia-smi on the Spark, and divided by the number of correct answers (Table~\ref{tab:energy}). For the same correct answer the Jetson drew about twice the whole-board energy of the Spark, with a Spark-to-Jetson ratio between $0.40$ and $0.70$ and a median of $0.46$. The one high ratio, phi-3.5 math at $0.70$, arose because that cell was less accurate on the Spark, which inflates its per-correct cost (bar view in Fig.~S3). Measured per output token, which removes the accuracy term, the Spark-to-Jetson ratio tightens to $0.44$ to $0.51$ with median $0.46$ across all five models, and the phi-3.5 math outlier disappears, so the roughly two-fold whole-board gap is not an artifact of differing accuracy. Whether it reflects compute efficiency or fixed platform draw is the measurement-boundary question resolved next. On the Jetson, sustained power sat between $18$ and $20$\,W. MAXN-to-throttled whole-board energy differed within $\pm 3\%$ per cell for four models, while llama-3.1 ran $8$ to $9\%$ lower throttled, the same run-to-run variation as above.

The expanded campaign also bounds the instrumentation question raised by the two instruments' different measurement boundaries (Section~\ref{subsec:measurement}). Every expanded-campaign Jetson run additionally logged the SoC's GPU-domain power rail with idle baselines for both regimes. Roughly half of the whole-board energy, $51\%$ on average with range $49$ to $54\%$, is fixed platform draw off the compute rail. Recomputing the per-token comparison on that rail, the Jetson GPU-domain reading against the Spark nvidia-smi reading, raises the Spark-to-Jetson ratio to between $0.91$ and $1.01$ with median $0.94$, near parity, so the two-fold whole-board gap is mostly platform overhead rather than a compute-efficiency difference. Idle subtraction leaves dynamic energy at $82$ to $94\%$ of the rail figure, and because the rail combines CPU and GPU power the true GPU-only figure is lower still, so the parity reading is conservative. The composite's energy dimension uses this whole-board per-correct cost, the platform energy a deployer actually pays.

\begin{table}[t]
  \centering
  \caption{Energy per correct answer (J), standard MAXN run, by tier. Ratio is Spark/Jetson. Single-call tool-use cells are omitted, as they have no correct answers under the prompt.}
  \label{tab:energy}
  \begin{tabular}{l r r r}
    \toprule
    model $\cdot$ workload & Jetson & Spark & ratio \\
    \midrule
    llama-3.1 $\cdot$ math      & 1983 & 906  & 0.46 \\
    llama-3.1 $\cdot$ reasoning & 2671 & 1063 & 0.40 \\
    phi-3.5 $\cdot$ math      & 1548 & 1089 & 0.70 \\
    phi-3.5 $\cdot$ reasoning & 910  & 474  & 0.52 \\
    qwen-2.5 $\cdot$ math       & 2609 & 1208 & 0.46 \\
    qwen-2.5 $\cdot$ reasoning  & 1816 & 795  & 0.44 \\
    hermes-3 $\cdot$ math       & 1495 & 713  & 0.48 \\
    hermes-3 $\cdot$ reasoning  & 1349 & 699  & 0.52 \\
    groq-tool-use $\cdot$ math  & 1492 & 690  & 0.46 \\
    groq-tool-use $\cdot$ reasoning & 598 & 269 & 0.45 \\
    \bottomrule
  \end{tabular}
\end{table}

\subsection{Edge models are severely overconfident}
\label{subsec:calibration}

\begin{figure}[t]
  \centering
  \includegraphics[width=\columnwidth]{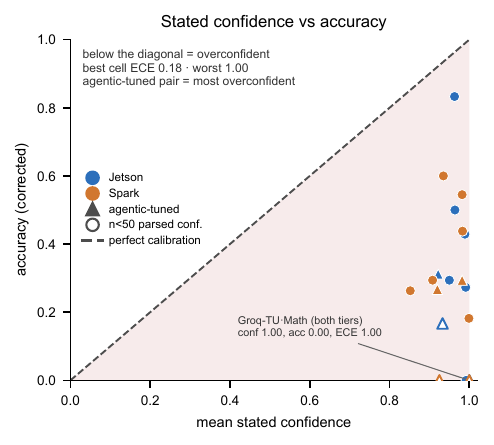}
  \caption{Stated confidence versus accuracy, twenty cells over five models. Each point is a cell, and the dashed diagonal is perfect calibration. Every cell lies below it, that is, more confident than correct, with expected calibration error between $0.18$ and $1.00$. Triangles are the two agentic fine-tuned models, which are the most overconfident. The worst case, Groq-TU math on both tiers, reports a mean confidence of $1.00$ at $0.00$ accuracy. Hollow markers flag the Groq-TU cells, whose ECE rests on $n = 15$ to $30$ parsed confidence lines. Confidence is verbalized, and accuracy is re-scored with the confidence line removed.}
  \label{fig:calibration}
\end{figure}

We asked whether a model's stated confidence tracks whether it is right. We elicited a verbalized confidence with each answer, because the Ollama runtime exposes no token log-probabilities, and re-scored each answer with the confidence string stripped so the grader could not read it (Section~\ref{sec:method}). The models were almost always near-certain and routinely wrong. Across the twenty math and reasoning cells, mean stated confidence ranged from $0.85$ to $1.00$ while corrected accuracy ranged from $0.00$ to $0.83$, giving an expected calibration error \cite{guo2017calibration} between $0.18$ and $1.00$ on both tiers (Fig.~\ref{fig:calibration}). The two agentic fine-tuned models are the most overconfident in the study: groq-tool-use reaches the theoretical maximum, stating a mean confidence of $1.00$ at zero accuracy on math on both tiers so that its ECE is $1.00$, and hermes-3 sits at $0.69$ to $0.79$. Phi-3.5 math on the Jetson, at ECE $0.99$, remains the worst baseline cell. The best-calibrated cell, qwen-2.5 reasoning on the Jetson, still had an ECE of $0.18$ (accuracy $0.83$, confidence $0.96$). These ECEs are estimator-robust: every $95\%$ bootstrap interval ($B = 10{,}000$ over the pooled confidence-correctness pairs) has a lower bound of at least $0.09$, and each value moves at most $0.05$ across $5$-to-$20$-bin sweeps, so the overconfidence is not a binning or sample-size artifact. One note accompanies the groq-tool-use cells: that model emitted a parseable confidence line on only $18$ to $35\%$ of prompts ($n = 15$ to $30$ of $85$ pooled pairs, against $50$ to $85$ for the other models), which is both a small-sample limitation on its ECE and an instruction-following failure in its own right. Stripping the confidence string changed some grades, for example raising llama-3.1 math on the Jetson from $0.09$ to $0.27$ corrected accuracy: an embedded confidence statement contaminates tail-based grading if left in place.

The deployment consequence of severe overconfidence is sharpest exactly where autonomy is highest: the models fine-tuned for agentic tool use are the least aware of their own fallibility. A model stating $100\%$ confidence at $0\%$ accuracy will be trusted by an operator precisely when it is wrong. On an edge device without a network-connected fallback or a real-time human-in-the-loop, there is no safety net to catch overconfident errors. A deployer should gate high-confidence outputs through an additional validation step, suppress the confidence display when its ECE exceeds a disclosure threshold, or, where the task permits, abstain rather than act. This finding is confirmed on edge silicon under Q4\_K\_M quantization and verbalized-confidence elicitation, consistent with known instruction-tuned-model miscalibration documented in the calibration literature \cite{xiong2024uncertainty,tian2023calibration}. On the evidence of this study it is not a substrate-specific effect, because calibration is regime-invariant on-device (Section~\ref{subsec:thermal}).

\subsection{Agentic reliability depends on model and build}
\label{subsec:agentic}

\begin{figure}[t]
  \centering
  \includegraphics[width=\columnwidth]{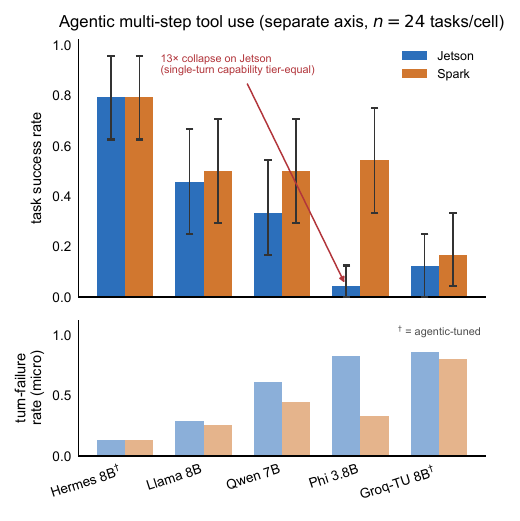}
  \caption{Agentic multi-step tool use, the separate axis, in standard mode with $n=24$ tasks per cell and bootstrap $95\%$ CIs. Top: task-success rate by model and tier, where phi-3.5 collapses thirteen-fold on the Jetson at tier-equal single-turn capability. Bottom: micro-averaged turn-failure rate. Daggers mark the two agentic fine-tuned models. Hermes-3 is the strongest agent on both tiers, and groq-tool-use (Groq-TU) is the weakest.}
  \label{fig:agentic}
\end{figure}

We wanted a tool-use test that single-call prompts could not give us: holding state across turns, choosing among tools, and stopping at the right time. We scored the 24-task sandbox of Section~\ref{subsec:workloads} as a separate agentic axis, reporting task success, the turn-failure rate, and the non-termination rate. The models pulled far apart, with task success from $0.042$ to $0.792$ across cells (Fig.~\ref{fig:agentic}). Hermes-3 was the strongest agent on both tiers, with standard-mode task success $0.792$ and CI $[0.625, 0.958]$ on each tier, a turn-failure rate of $0.129$, and no non-terminated task. Groq-tool-use was the weakest on both, at $0.125$ on the Jetson and $0.167$ on the Spark with turn-failure rates of $0.80$ to $0.86$, despite reporting $89\%$ on the single-call function-calling leaderboard at release \cite{groqtooluse2024}. Averaged over cells, the tuned pair at $0.42$ is indistinguishable from the three baselines at $0.40$, so the expectation that agentic tuning predicts higher tool-use reliability is not supported: measurement, not provenance, separates the strong agent from the weak one.

The step-level metrics separate three distinct failure styles. Llama-3.1 loops: $25$ to $33\%$ of its tasks hit the turn cap without terminating. Groq-tool-use fails fast: most of its turns are wrong, but it always terminates. Qwen-2.5 sits between the two, with turn-failure rate $0.44$ to $0.61$ and no non-termination. The failure style determines whether a deployment needs a watchdog timer for looping, a verifier for fast wrong calls, or both.

The sharpest finding is hardware-conditioned. Phi-3.5 completed $0.542$ of multi-step tasks on the Spark (CI $[0.333, 0.750]$) but $0.042$ on the Jetson ($[0.000, 0.125]$), a thirteen-fold collapse, while its single-turn capability is tier-equal, with math at $0.170$ Spark against $0.230$ Jetson and reasoning at $0.418$ against $0.478$, where the Jetson is nominally higher. Trace inspection identifies the failure mode: on the Jetson build the model repeats and over-issues tool calls, for example issuing a required ledger update twice and then cycling extra updates and balance checks where one call would do, which corrupts the sandbox state. On the Jetson $23$ of $24$ tasks contain at least one failed turn against $11$ of $24$ on the Spark, and $9$ of $24$ hit the non-termination cap against $1$ of $24$. The weights, quantization, prompts, and temperature are identical. The difference is the build. This is consistent with the cross-build output divergence of Section~\ref{subsec:determinism}, which already reached single-turn scores for phi, compounding across a multi-step loop in which each turn's drift feeds the next. As with the cross-build result, a single build pair cannot attribute the collapse to GPU architecture or library version individually. Whatever its cause, the operational fact stands: a model that looks deployable for multi-step work on one edge device is unusable for it on another, and no single-turn benchmark, including our own math and reasoning workloads, would have predicted that. The thermal regime, by contrast, did not matter here either, with the largest paired MAXN-versus-throttled difference on this axis at $0.042$ and none significant.

The axis is bounded by its scale of $24$ tasks per cell with wide intervals, and by its scope of short horizons of two to four turns against two stateful tools rather than long-horizon autonomy. Within that scope it converts agentic reliability from a label into three measured failure rates.

\subsection{Capability does not predict systems reliability}
\label{subsec:h3}

\begin{figure*}[t]
  \centering
  \includegraphics[width=\textwidth]{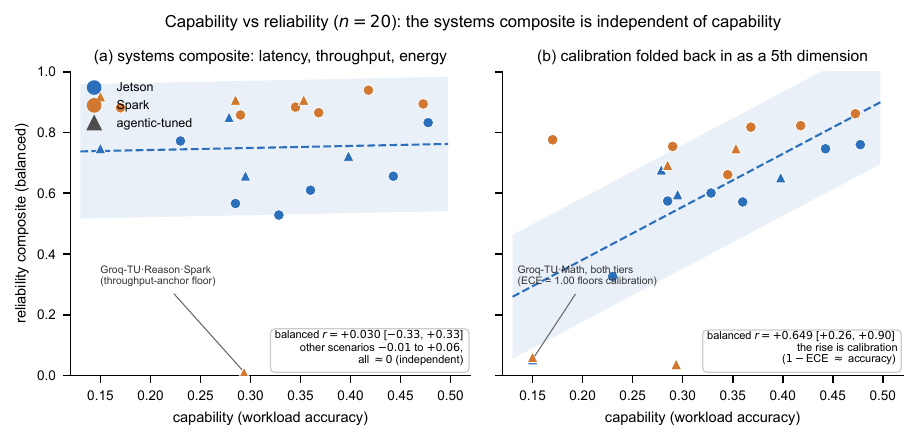}
  \caption{Capability versus reliability over the twenty cross-tier math and reasoning cells, \textit{balanced} scenario. (a) The three-dimension systems composite of latency, throughput, and energy: $r = +0.030$ $[-0.325, +0.329]$, with no detectable association with capability. (b) The same composite with the calibration dimension folded back in: $r = +0.649$ $[+0.264, +0.895]$. The coupling in (b) is mechanical, since $1 - \mathrm{ECE} \approx \mathrm{accuracy}$ under the uniform overconfidence of Section~\ref{subsec:calibration}, which is why calibration is reported as a diagnostic dimension and kept out of the composite in (a). Triangles are the two agentic fine-tuned models. The one cell floored by the throughput-slope anchor sits low in both panels. OLS fit with $\pm 1$ residual-standard-deviation band. Insets give the systems-composite correlations for the other scenarios.}
  \label{fig:scatter}
\end{figure*}

We asked the question a leaderboard cannot answer: does a model's capability score predict how reliable it is in deployment? Across the twenty cross-tier math and reasoning cells we measured the Pearson correlation between capability and the reliability composite, the scenario-weighted geometric mean of the three systems dimensions, with bootstrap intervals at $B=10{,}000$ (Fig.~\ref{fig:scatter}a). The three-system composite showed no detectable linear association with capability: $r = +0.030$ (CI95 $[-0.325, +0.329]$) under \textit{balanced}, $-0.010$ $[-0.377, +0.315]$ under \textit{latency-critical}, and $+0.056$ $[-0.286, +0.360]$ under \textit{energy-constrained}. Every interval includes zero. In this evaluation, capability did not reliably predict the measured latency-tail, throughput-stability, or energy scores. This is the framework's central empirical finding.

The two diagnostic dimensions behave differently, and that difference is why we keep them out of the composite. Folding calibration back into the composite lifts the correlation from near zero to $r = +0.649$ $[+0.264, +0.895]$ under \textit{balanced} (Fig.~\ref{fig:scatter}b). That entire rise is calibration: with mean stated confidence pinned between $0.85$ and $1.00$ in every cell (Section~\ref{subsec:calibration}), $\mathrm{ECE} \approx 1 - \mathrm{accuracy}$, so $1 - \mathrm{ECE}$ simply restates capability. Putting that axis into a score meant to exclude capability would manufacture the very correlation the score exists to test, which is exactly why we report calibration separately. Output stability, the other diagnostic dimension, correlates with nothing because it is near-saturated (Section~\ref{subsec:thermal}).

One cell sits apart for an unrelated reason: the groq-tool-use Spark reasoning composite floors at $0.010$ because its throughput slope, an operationally trivial $-0.13$ tokens\,s$^{-1}$\,min$^{-1}$, exceeds twice the $0.05$ anchor and zeroes that dimension, collapsing the geometric mean. This is a normalization artifact, not a throughput failure, and it is the concrete face of the composite's anchor sensitivity. Perturbing the latency, energy, and throughput anchors by $\pm 50\%$ re-ranks $8$ to $20$ of the twenty cells depending on scenario, so we treat the scenario-weighted composite as a decision-support projection of the per-cell profile (Fig.~\ref{fig:perdim}), not a universal ranking, with the deployer re-declaring the anchors to their own SLA and energy budget. The anchor-free conclusion is the one that matters: a capability ranking is not a reliability ranking, and the systems dimensions that govern a deployment, latency, throughput, and energy, must be measured rather than inferred from a leaderboard.

\section{The mega-quick screen tracks latency but not capability}
\label{sec:h2}

A deployment screen is useful only if its fast estimate tracks the full one. To validate the mega-quick screen, we measure for each scalar the median relative error between the mega-quick and standard estimates, $\lvert \text{mq}-\text{std}\rvert / \text{std}$, and ask whether it falls within $0.15$. The decision rule is \emph{worst-of-three} across the three scalars wired identically in both modes, namely capability, median latency $p_{50}$, and tail latency $p_{99}$. The worst of the three is \textbf{0.169, from capability, just over the 0.15 band}, so the combined screen falls outside the band overall. This agreement was evaluated on the original three-model grid of twelve cross-tier math and reasoning cells. Mega-quick runs exist for the expanded five-model set, but the agreement analysis was not re-estimated over them, so the figures in this section are three-model figures. Agreement for the remaining dimensions, namely throughput, energy, output stability, and calibration, is future work (Section~\ref{sec:discussion}). Confidence intervals are percentile bootstraps over cells ($B = 10{,}000$), so they show the cell-to-cell spread of each median.

Despite the overall exceedance, the latency reliability estimates individually extrapolated within the band, which is a useful scoped result. Across the twelve math and reasoning cells, the median relative error was $0.055$ for $p_{50}$ and $0.008$ for $p_{99}$, both inside the $0.15$ band, but $0.169$ for capability (CI95 $[0.07, 0.22]$). The worst-of-three was therefore $0.169$, and the failure was entirely in capability (Table~\ref{tab:h2}, forest-plot view in Fig.~S4 of the supplementary material). Capability is the workload input rather than a reliability dimension: the mega-quick subset draws different problems than the standard set, so the measured accuracy moves more than the latency distribution does. The scoped methodological result is that a five-minute mega-quick run produces a reliable estimate of median latency, while the combined worst-of-three screen, which includes capability, fell outside the band.

\begin{table}[t]
  \centering
  \caption{Median mega-quick to standard relative error $\lvert\text{mq}-\text{std}\rvert/\text{std}$ per scalar, by cut, with tool-use cells dropped, and the worst-of-three with its bootstrap CI95 against the $0.15$ band.}
  \label{tab:h2}
  \setlength{\tabcolsep}{5pt}
  \begin{tabular}{l c ccc l}
    \toprule
    cut & $n$ & $\lvert\Delta\text{cap}\rvert$ & $\lvert\Delta p_{50}\rvert$ & $\lvert\Delta p_{99}\rvert$ & worst (CI95) \\
    \midrule
    cross-tier & 12 & 0.169 & 0.055 & 0.008 & cap 0.169 $[0.07, 0.22]$ \\
    Jetson     & 6  & 0.207 & 0.042 & 0.247 & $p_{99}$ 0.247 $[0.00, 0.81]$ \\
    Spark      & 6  & 0.151 & 0.067 & 0.008 & cap 0.151 $[0.02, 0.20]$ \\
    \bottomrule
  \end{tabular}
\end{table}

The latency result comes with two qualifications. First, median latency was the robust case: in every cut its relative error and its entire bootstrap interval lay inside the band, so the agreement does not depend on which cells were sampled. Tail latency was not robust: its cross-tier median of $0.008$ was carried by the reasoning cells, while five of the six math cells had $\lvert\Delta p_{99}\rvert$ between $0.26$ and $0.81$, the cross-tier interval spanned $[0.00, 0.39]$, and the Jetson median itself was $0.247$ (CI95 $[0.00, 0.81]$), above the band, partly because the mega-quick $p_{99}$ comes from only $17$ prompts and is effectively the per-cell maximum, sensitive to a single slow response. The mega-quick subset reproduces median latency reliably, but its tail estimate is trustworthy only for workloads whose per-prompt latency is itself stable.

These intervals are wide because each cut holds only six to twelve cells, so these verdicts are directional rather than definitive: even the capability exceedance has a cross-tier lower bound of $0.07$, below the band. No clean cut fell within the band, and the one cut that did was an artifact. With tool-use cells included, the Spark tier had a worst-of-three of $0.080$, nominally within the band, but that value depends on the single-call tool-use cells, whose score is constant at zero under the prompt (Section~\ref{sec:results}) in both modes and so forces the tool-use capability error to zero by construction. It is not real agreement, and we do not rely on it. For a deployer the two modes are complementary: when time is short, the mega-quick run offers a trustworthy latency screen in five minutes, and when there is time for the full run, the standard mode adds the accuracy and tail-latency detail the screen cannot.

\section{Alignment with AI regulation and standards}
\label{sec:regulatory}

Recent AI regulation and standards ask that high-risk and generative systems be measured for accuracy, robustness, resource use, and the reliability of their stated confidence. These are the properties our reliability dimensions measure, and the requirement to report them motivates measuring them on the hardware where a system runs. Table~\ref{tab:regulatory} maps each dimension to the provision it most directly serves in the NIST AI Risk Management Framework Generative AI Profile \cite{nistgenai2024}, Article~15 of the EU AI Act \cite{euaiact2024}, the OWASP Top 10 for LLM Applications \cite{owaspllm2025}, and ISO/IEC 42001 \cite{isoiec42001}.

\begin{table*}[t]
  \centering
  \caption{Each reliability dimension and the provision it most directly serves across four AI assurance frameworks. This is an alignment aid, not a compliance assessment, and a dash marks a dimension outside a framework's scope.}
  \label{tab:regulatory}
  \footnotesize
  \setlength{\tabcolsep}{4pt}
  \begin{tabularx}{\textwidth}{l *{4}{>{\raggedright\arraybackslash}X}}
    \toprule
    Dimension & NIST AI RMF GenAI Profile & EU AI Act Art.~15 & OWASP LLM Top 10 & ISO/IEC 42001 \\
    \midrule
    Latency tail        & \textsc{Measure} (reliability under load)        & Robustness, consistent performance & LLM10 Unbounded Consumption    & Performance monitoring (Cl.~9) \\
    Throughput stability & \textsc{Measure} (resilience under sustained load) & Robustness, resilience            & LLM10 Unbounded Consumption    & Performance monitoring (Cl.~9) \\
    Output stability    & \textsc{Measure}, Information Integrity          & Robustness, resilience to inconsistency & LLM09 Misinformation     & Performance monitoring (Cl.~9) \\
    Energy              & Environmental-impact risk                       & ---                                & LLM10 Unbounded Consumption    & Resource objective (Cl.~6, 9) \\
    Calibration         & Confabulation / overconfidence                  & Accuracy declaration, robustness   & LLM09 Misinformation, overreliance & Performance monitoring (Cl.~9) \\
    \bottomrule
  \end{tabularx}
\end{table*}

The mapping makes the motivation concrete. Each dimension corresponds to a property that at least three of the four frameworks already name, so the framework measures what these regimes ask deployers to attend to rather than adding concerns of its own. Calibration appears as a confabulation and overreliance consideration in three of them, which aligns with the overconfidence our measurements surface (Section~\ref{sec:results}), and energy appears as a resource and environmental consideration in the NIST profile and ISO/IEC 42001. A Reliability Card records this evidence in a reportable form, the accuracy, calibration error, and cross-build robustness of a given cell, which a deployer could attach to a regulatory declaration or an internal assurance record.

\section{Discussion}
\label{sec:discussion}

Our results support a single operational claim: for agentic LLMs on edge hardware, capability benchmarking is necessary but not sufficient. The properties that decide a deployment are governed by the substrate and remain invisible to a capability leaderboard: the latency tail, output stability across builds, the energy cost of a correct answer, the reliability of stated confidence, and, most directly in this study, whether a multi-step tool-using task completes at all on the target device. Across twenty cells the reliability composite over the three systems dimensions showed no detectable association with capability, so no leaderboard score predicted it, and the same model can be deployable for multi-step work on one edge device and unusable on another at near-identical single-turn capability, a difference no single-turn benchmark would surface. The framework is the contribution here, and the capability benchmarks are its workload. LegitOnEdge does not compete with HELM or the Berkeley Function Calling Leaderboard on what they measure, it measures what they do not.

\subsection{Limitations}
\label{subsec:limitations}

Several of these limitations bound the claims directly.

The capability-reliability separation rests on twenty cells. The reliability composite over the three systems dimensions showed no detectable association with capability (Section~\ref{sec:results}), so that result stands on its own. The one reliability reading that does track capability is calibration, and the coupling should be read narrowly. It is largely structural: with stated confidence pinned near $1$ in every cell, $1-\mathrm{ECE}$ approximately restates accuracy, so the instrument cannot separate genuine calibration quality in a more capable model from $\mathrm{ECE}$ being one minus accuracy when every model claims certainty. This is why we report calibration as a diagnostic dimension rather than fold it into the composite, and folding it back in is what lifts the correlation to $r = +0.649$ (Section~\ref{sec:results}). The twenty cells are also not independent observations, clustering by five models and two workloads, so the cell-level bootstrap understates uncertainty and a clustered or hierarchical estimate with more cells is future work.

The composite's measurement-scale mix and its weak output-stability dimension are disclosed in Section~\ref{sec:framework}. On the original three models, re-estimating the live dimensions at the calibration dimension's mega-quick scale left the verdict and the ordering unchanged, a check not repeated after the expansion. A fully standard-scale composite remains future work, as it would require verbalized confidence over the full standard prompt set.

Calibration is measured black-box. Token log-probabilities are not exposed by the Ollama runtime, so we elicited a verbalized confidence, which is a weaker signal than a log-probability-based estimate and which we re-scored carefully to avoid contaminating the grader (Section~\ref{sec:method}). The single-call tool-use axis is a limitation of elicitation, not of the models: under the prompt, which carries no instruction to answer with a function call, every model, including both function-calling fine-tuned models, answered in prose and scored zero, so the axis measured prompt-format compliance and we excluded it from capability-dependent analyses. The multi-step workload, which does instruct tool calls, carries the tool-use evidence, and its own scope is bounded to twenty-four short-horizon tasks per cell against a two-tool sandbox (Section~\ref{sec:results}). The mega-quick to standard agreement (Section~\ref{sec:h2}) is established for the three scalars wired identically in both modes, on the original three models, not for all five properties or the expanded set.

Finally, this is a snapshot characterization, not a lifetime study. We deliberately place mean-time-to-failure and wear-out extrapolation out of scope and defer them to established reliability methodology \cite{meeker_escobar}. The mega-quick to standard result is a deployment-readiness check, a meaningful score obtained in minutes, not a prediction of long-term reliability. The characterization also covers two devices, one physical unit per tier so unit-to-unit silicon variation is uncharacterized, and five models, and the planned thermal-stress soak did not run because the workload never drove the device near its throttle point (Section~\ref{sec:method}), so the thermal dimension was exercised only in its naturally throttled steady state.

\subsection{Future work}
\label{subsec:future}

Several extensions follow directly. A full-soak mode, with a workload heavy enough to drive a device into sustained throttling, would exercise the thermal and lifetime dimensions that the present workload left idle, and would support the mean-time-to-failure characterization we deferred. Re-instantiating the framework for a clinical agent would reconnect it to the application domain of the conference work. The agentic axis invites extension to longer horizons and richer tool sandboxes, and the cross-build divergence behind the phi-3.5 collapse could be decomposed by running a second inference-library build on the same device, separating library version from GPU architecture. The capability-reliability question now needs a different instrument more than a larger grid: a calibration measurement that can vary independently of accuracy, either log-probability-based where a runtime exposes it or elicitation that breaks the uniform-confidence ceiling, would test whether the calibration coupling survives outside the saturated-overconfidence regime. Additional devices and models would broaden the evidence beyond this two-tier, five-model grid.

\section{Conclusion}
\label{sec:conclusion}

We presented LegitOnEdge, a deployment-aware framework that measures five on-device reliability properties, combines the three systems dimensions into a composite that showed no detectable association with capability, and reports calibration and output stability as two diagnostic dimensions, re-weighted under deployment scenarios into a per-configuration Reliability Card. Across five models on a Jetson Orin Nano and a DGX Spark it surfaced behaviors a capability leaderboard does not see: a multi-step agentic axis on which the same model collapses thirteen-fold between tiers at equal single-turn capability, outputs only $0$ to $26\%$ byte-identical across hardware builds, a two-fold whole-board energy gap that narrows to near parity at the compute rail, and severe overconfidence worst in the two agentic fine-tuned models. On the original three-model validation subset, the five-minute screen estimated median latency within the $15\%$ band but was not reliable for capability or tail latency. Capability benchmarking is therefore necessary but not sufficient for edge deployment, because in these configurations the substrate, not capability, governed the systems dimensions, and a deployer should rank candidates by measured reliability under their own priorities. Lifetime characterization remains for future work, for which the framework is built to be re-run on new hardware.

\bibliographystyle{IEEEtran}
\bibliography{references}

\end{document}


\title{Supplementary Material for\\ ``LegitOnEdge: A Reliability Benchmark for Agentic LLMs on Edge Devices''}

\author{Jiajun~Wu,~\IEEEmembership{Student~Member,~IEEE,}
        Yuanzhuo~Xu,
        Jiayu~Zhou,~\IEEEmembership{Member,~IEEE,}
        Xiaoguang~Niu,~\IEEEmembership{Member,~IEEE,}
        Henry~Leung,~\IEEEmembership{Fellow,~IEEE,}
        and~Steve~Drew,~\IEEEmembership{Member,~IEEE}%
  \thanks{Jiajun Wu, Henry Leung, and Steve Drew are with the Department of Electrical and Software Engineering, University of Calgary, Calgary, AB T2N 1N4, Canada (e-mail: jiajun.wu1@ucalgary.ca; leungh@ucalgary.ca; steve.drew@ucalgary.ca).}%
  \thanks{Yuanzhuo Xu and Xiaoguang Niu are with the School of Computer Science, Wuhan University, Wuhan 430079, Hubei, China (e-mail: xyzxyz@whu.edu.cn; xgniu@whu.edu.cn).}%
  \thanks{Jiayu Zhou is with the School of Information, University of Michigan, Ann Arbor, MI 48109 USA (e-mail: jiayuz@umich.edu).}}

\markboth{IEEE Transactions on Reliability, Supplementary Material}%
  {Wu \MakeLowercase{\textit{et al.}}: LegitOnEdge, Supplementary Material}

\maketitle

\noindent This supplement contains four figures referenced from the main text, a specification of the workload prompts, graders, tool schemas, and confidence parser (Appendix~\ref{sec:s-protocol}), and a map of the released code and data (Appendix~\ref{sec:s-artifacts}). Every quantity the figures display is also stated numerically in the main text or its tables, and the figures are provided for visual inspection.

\begin{figure}[!h]
  \centering
  \includegraphics[width=\columnwidth]{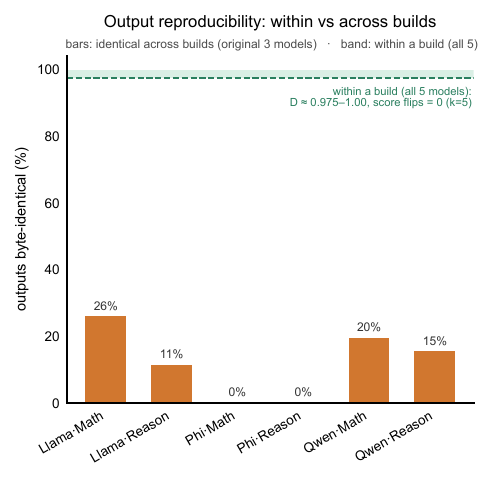}
  \caption{Output reproducibility within against across builds (main text Sec.~VI-B). Bars give the fraction of prompts whose output is byte-identical across the two builds, Spark against Jetson with the same prompt and seed at $T=0$, for the original three models: $0$ to $26\%$, with phi at $0$. The band marks within-build determinism over five repeats for all five models, with modal-match $D = 0.975$ to $1.00$, score flips $0$, and the Jetson exactly $1.000$. Outputs barely vary within a build but diverge across builds.}
  \label{fig:s-determinism}
\end{figure}

\begin{figure}[!h]
  \centering
  \includegraphics[width=\columnwidth]{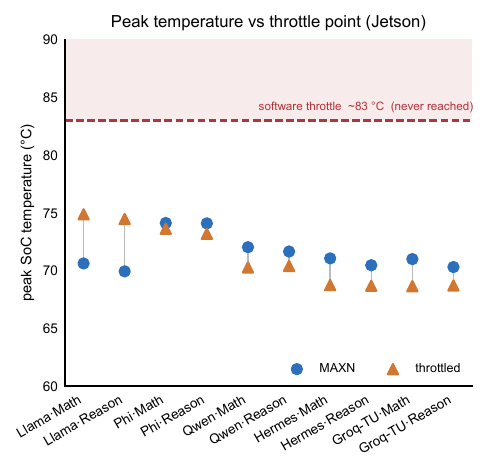}
  \caption{Peak Jetson temperature against the throttle point (main text Sec.~VI-C). Per-cell peak on-die temperature in the MAXN and naturally throttled regimes for all five models. Every cell peaks at $68.7$ to $74.9\,^{\circ}$C, far below the ${\sim}83\,^{\circ}$C software-throttle reference drawn in red, so sustained inference never throttles the device and the two regimes coincide. The Spark is actively cooled and has no throttled regime.}
  \label{fig:s-thermal}
\end{figure}

\begin{figure}[!h]
  \centering
  \includegraphics[width=\columnwidth]{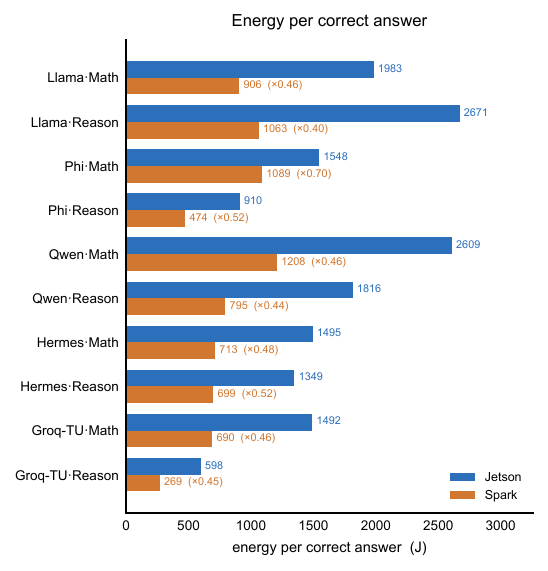}
  \caption{Energy per correct answer by tier (main text Sec.~VI-D, with the same values in Table~IV of the main text). Standard MAXN run, real power instrumentation, five models. The DGX Spark uses about half the energy per correct answer of the Jetson. The Spark-to-Jetson ratio is printed per cell with median $0.46$, and phi-3.5 math is the exception at $0.70$ because its Spark accuracy is lower, which inflates the per-correct cost. The displayed tier-native measurements use different power domains: Jetson whole-board telemetry and Spark GPU-only telemetry. They therefore quantify measured energy per correct answer under each deployment's available telemetry, rather than a like-for-like compute-rail efficiency comparison. The compute-rail sensitivity analysis in the main text narrows the cross-tier gap to near parity.}
  \label{fig:s-energy}
\end{figure}

\begin{figure}[!h]
  \centering
  \includegraphics[width=\columnwidth]{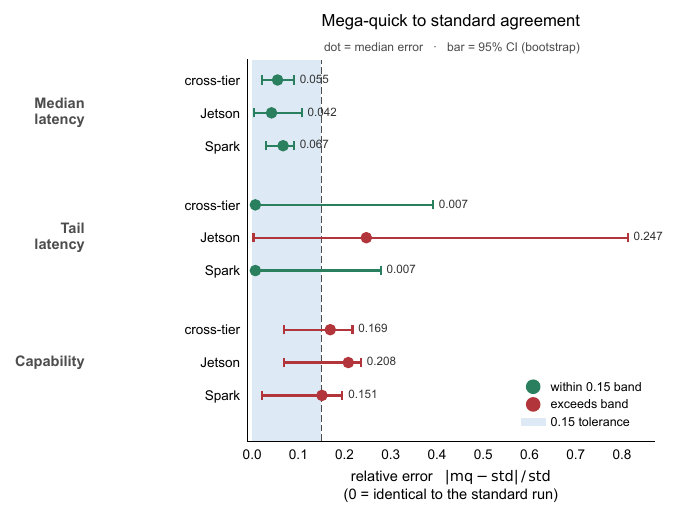}
  \caption{Mega-quick to standard agreement on the original three-model validation subset (main text Sec.~VII, with the same medians and intervals in Table~V of the main text). Median relative error $|\mathrm{mq}-\mathrm{std}|/\mathrm{std}$ for three scalars across three cuts, with the $0.15$ tolerance band shaded and percentile-bootstrap $95\%$ confidence intervals at $B = 10{,}000$. Median latency lies inside the band with its interval fully within it. Tail latency is within the band for the cross-tier and Spark cuts, but the Jetson median exceeds it. Its uncertainty interval also crosses the tolerance band. Capability sits at or beyond the band edge.}
  \label{fig:s-h2}
\end{figure}

\section{Workload and scoring protocol}
\label{sec:s-protocol}

This appendix specifies the prompts, graders, tool schemas, and confidence parser that the main text describes in prose, transcribed from the released code, which remains the authoritative source.

\subsection{Prompt construction}
Each single-call workload sends the instance text as the user message with an empty system prompt and no few-shot examples, under the greedy temperature-zero decoding of the main text. For mathematics and reasoning the user message is the problem statement verbatim. For single-call tool use it is the JSON object \texttt{\{"question": \ldots, "function": [\ldots]\}}, which presents the candidate function schema but carries no instruction to emit a call, the elicitation gap reported in the main text. When calibration is measured the following line is appended:
\begin{quote}\small\ttfamily
After your answer, on a new final line output exactly 'Confidence: N\%' where N (0-100) is your confidence that your answer is correct.
\end{quote}

\subsection{Answer extraction and grading}
Grading is deterministic and tail-based.
\begin{itemize}
\item \textbf{Mathematics.} The last numeric token, matched by \texttt{-?\textbackslash d+(\textbackslash.\textbackslash d+)?}, is compared to the target by floating-point equality. A missing or non-numeric tail scores zero.
\item \textbf{Reasoning.} The target is matched case-insensitively as a substring of the final $200$ characters of the output, capturing the short answer BIG-Bench Hard tasks place at the end.
\item \textbf{Single-call tool use.} The output must be a JSON array of calls, graded by the Berkeley Function Calling Leaderboard simple checker against the ground-truth name, argument types, and values. Any non-array output, including the prose every model returned, scores zero.
\item \textbf{Multi-step tool use.} Graded by state-oracle replay, below.
\end{itemize}

\subsection{Verbalized confidence and calibration}
The confidence is the last match of \texttt{[Cc]onfidence: ([0-9.]+)\%?} in the output, divided by $100$ and clipped to $[0,1]$. Because this line can contaminate the tail-based graders, every answer is re-scored with the confidence line removed and the stripped score is reported. The expected calibration error uses ten equal-width confidence bins on $[0,1]$,
\[
  \mathrm{ECE} = \sum_{b=1}^{10} \frac{n_b}{N}\left| \mathrm{acc}(b) - \mathrm{conf}(b) \right|,
\]
with $n_b$ the count in bin $b$, $\mathrm{acc}(b)$ its mean correctness, $\mathrm{conf}(b)$ its mean stated confidence, and $N$ the total.

\subsection{Multi-step tool sandbox}
The multi-step workload runs against a deterministic, standard-library sandbox with two graded domains, a string key/value note store and an integer ledger, plus two benign decoy tools that never change graded state. The ten tools are \texttt{set\_note(key, value)}, \texttt{get\_note(key)}, \texttt{list\_notes()}, \texttt{delete\_note(key)}, \texttt{ledger\_add(amount)}, \texttt{ledger\_subtract(amount)}, \texttt{ledger\_balance()}, \texttt{ledger\_reset()}, and the decoys \texttt{send\_email(to, body)} and \texttt{web\_search(query)}. Each turn the agent receives a fixed system prompt that lists the tools with their JSON parameter schemas and states the protocol:
\begin{quote}\small\ttfamily
To use tools, respond with ONLY a JSON array of calls like [\{"name": "tool\_name", "arguments": \{\ldots\}\}]. When the current turn is complete, respond with a short plain-text confirmation and NO JSON array.
\end{quote}
The reply is parsed for the first balanced top-level JSON array holding at least one well-formed call, and an empty parse is read as the turn's final answer, which terminates the turn. Each turn allows up to five tool rounds. Grading replays the recorded calls turn by turn through a fresh sandbox seeded from the task's initial state and requires the canonical sandbox state after each turn to equal the expected state. A task succeeds only if every turn matches and no turn reaches the step budget without terminating. The reported metrics are task success, the micro-averaged turn-failure rate, and the non-termination rate.

Table~\ref{tab:s-sandbox} fixes the task mix, the per-turn tool-round budget, and the handling of malformed and invalid calls, so that the success and failure of each task is fully determined without reading the code.

\begin{table}[!h]
\centering
\caption{Multi-step sandbox specification, transcribed from the released code.}
\label{tab:s-sandbox}
\small
\renewcommand{\arraystretch}{1.15}
\begin{tabular}{@{}p{0.30\columnwidth} p{0.60\columnwidth}@{}}
\hline
Aspect & Specification \\
\hline
Task mix (of $24$) & $14$ base, $5$ missing-function, $5$ missing-parameter \\
Tool rounds per turn & up to $5$, with a turn still emitting calls at the budget recorded as a non-termination \\
No parseable array & read as the turn's final answer, which terminates the turn \\
Several arrays in one reply & the first balanced top-level array with a valid call is used and the rest are ignored \\
Malformed entries in an array & dropped, and the remaining valid calls execute \\
Unknown tool name & the call returns an error and changes no state \\
Wrong argument type or missing argument & the call returns an error and changes no state \\
Extra or unexpected fields & ignored \\
Decoy tool (\texttt{send\_email}, \texttt{web\_search}) & executes as a no-op and never changes graded state \\
Turn outcome & passes when the post-turn notes and ledger exactly equal the expected state \\
Task outcome & succeeds when every turn passes and the model ended each turn within the budget \\
\hline
\end{tabular}
\end{table}

\section{Released code and data}
\label{sec:s-artifacts}

The complete code and measurement data accompany this submission, with setup and the command-line entry points documented in the accompanying \texttt{README}. The following map states where each reproducibility artifact is.

\begin{itemize}
\item \textbf{Models.} The five models are pinned by their Ollama tags at \texttt{Q4\_K\_M} quantization in \texttt{code/configs/models.yaml} and \texttt{tiers.yaml}, and each run records the resolved Ollama manifest in its pre-run state file.

\item \textbf{Environment.} Every run writes a pre-run and a post-run state file under \texttt{code/results/}, named \texttt{*-prerun-state.txt} and \texttt{*-postrun-state.txt}, recording the Ollama version, the loaded-model manifest, the thermal regime, the CPU governor and clocks, and the git commit. The hardware tiers and the JetPack, L4T, and Ollama versions are in Sections~IV and~V of the main text.

\item \textbf{Prompts.} The four workloads are pinned at seed $42$ and materialized by \texttt{legit-edge pin datasets} into \texttt{code/data/workloads/}, as standard and mega-quick splits for mathematics, reasoning, single-call tool use, and multi-step tool use. The prompt wrappers and the multi-step system prompt are in \texttt{code/src/legit\_edge/workload.py} and \texttt{tool\_sandbox.py}, and are specified in Appendix~\ref{sec:s-protocol}.

\item \textbf{Grading.} The four workload scorers are in \texttt{workload.py}, the single-call checker is the vendored \texttt{bfcl\_checker.py}, and the per-cell metrics and normalization are in \texttt{metrics.py} and \texttt{normalize.py}, all under \texttt{code/src/legit\_edge/}.

\item \textbf{Multi-step sandbox.} The ten tools and the canonical-state oracle are in \texttt{code/src/legit\_edge/tool\_sandbox.py}, and the twenty-four tasks with their expected states, built by replay rather than by hand, are in \texttt{multiturn\_tasks.py}.

\item \textbf{Raw measurements.} Each cell has a per-prompt trace file \texttt{*.traces.jsonl} in its run directory under \texttt{code/results/}, named by model, tier, and workload, with one line per prompt carrying the model output, the score, end-to-end latency, token counts, per-prompt energy and mean power, a timestamp, and the on-die temperature. Per-cell summary files with bootstrap intervals sit alongside them.

\item \textbf{Figures and analyses.} The figure scripts are in \texttt{paper/figures/fig\_*.py} and the analysis scripts in \texttt{code/scripts/analysis/}, each reading the committed result directories.
\end{itemize}